\documentclass[preprint]{aastex701}

\newcommand{\maven}{{MAVEN}}

\begin{document}

\title{Intermittency in Solar Wind Turbulence Upstream of Mars: A Statistical Study based on MAVEN Observations}

\author[0009-0007-5853-686X]{In\'es Llorca}
\email{i.llorca@df.uba.ar}
\affiliation{Universidad de Buenos Aires, Facultad de Ciencias Exactas y Naturales, Departamento de Física, Ciudad Universitaria, 1428 Buenos Aires, Argentina.}
\affiliation{CONICET - Universidad de Buenos Aires, Instituto de Física Interdisciplinaria y Aplicada (INFINA), Ciudad Universitaria, 1428 Buenos Aires, Argentina.}

\author[0000-0001-9210-0284]{Norberto Romanelli}
\email{norberto.romanelli@nasa.gov}
\affiliation{Department of Astronomy, University of Maryland, College Park, MD, USA}
\affiliation{Planetary Magnetospheres Laboratory, NASA Goddard Space Flight Center, Greenbelt, MD, USA}

\author[0000-0002-1272-2778]{Nahuel Andr\'es}
\email{nandres@df.uba.ar}
\affiliation{Universidad de Buenos Aires, Facultad de Ciencias Exactas y Naturales, Departamento de Física, Ciudad Universitaria, 1428 Buenos Aires, Argentina.}
\affiliation{CONICET - Universidad de Buenos Aires, Instituto de Física Interdisciplinaria y Aplicada (INFINA), Ciudad Universitaria, 1428 Buenos Aires, Argentina.}
\affiliation{Institut Franco-Argentin de Dynamique des Fluides pour l’Environnement (IFADyFE), Universidad de Buenos Aires, CONICET, CNRS (IRL 2027). Buenos Aires, Argentina}

\begin{abstract}
Intermittency in magnetohydrodynamic (MHD) turbulence plays a key role in plasma heating, energy dissipation, and particle acceleration. Despite extensive studies in the inner and outer heliosphere, the radial evolution of intermittency in the solar wind upstream of Mars has not been characterized. Using 1045 selected solar wind intervals of 90-min duration from Mars Atmosphere and Volatile EvolutioN (MAVEN) observations from 2014--2019, we present a statistical study of intermittency as a function of heliocentric distance $R$ ($1.38-1.67$~au) and advection time, $\tau_\mathrm{adv}=R/V_\mathrm{SW}$, where $V_\mathrm{SW}$ is the solar wind bulk speed. Intermittency is quantified through two complementary higher-order statistical diagnostics applied to magnetic field increments: the scale-dependent kurtosis (SDK) and the normalized scaling exponents $\zeta(p)/\zeta(3)$ of structure functions up to order $p = 6$, obtained under the extended self-similarity (ESS) hypothesis. We find that the character of magnetic field fluctuations within the inertial range is strongly scale-dependent: near the transition region ($20$--$100\,d_i$, where $d_i$ is the ion inertial length), fluctuations exhibit monofractal, super-Gaussian statistics, whereas deeper in the inertial range ($100$--$1000\,d_i$), they display multifractal, intermittent statistics. No robust global trend in intermittency is detected as a function of either $R$ or $\tau_\mathrm{adv}$. However, the SDK analysis reveals a localized enhancement in non-Gaussianity at transition-region scales for intervals near aphelion relative to perihelion, which disappears when $\tau_\mathrm{adv}$ is used as the ordering parameter instead of $R$. These results extend the characterization of solar wind intermittency to $1.38$--$1.67$~au, a transitional radial regime between the trends observed in the inner and outer heliosphere.
\end{abstract}


\section{Introduction}
\label{sec:intro}

Turbulence is a ubiquitous phenomenon in nature, spanning a wide range of physical scales, from the smoke rising from a chimney to the intergalactic medium \citep{Alexakis2018,Verscharen2019}. In a fully turbulent plasma flow, kinetic and magnetic fluctuations are distributed over a broad range of spatial and temporal scales. Between the large scales at which energy is injected and the small scales at which it dissipates lies the inertial range, where energy cascades across scales through nonlinear interactions \citep{Pope2001,M2011}. Because it can be sampled in situ over scales inaccessible to laboratory experiments, the solar wind provides a unique, naturally occurring setting for studying turbulence in astrophysical and collisionless plasmas \citep[see][and references therein]{Bruno2013}. As it expands throughout the heliosphere \citep{Parker1958}, the solar wind develops a strongly turbulent character whose power spectral density exhibits an inertial range with a power-law scaling $f^{-\alpha}$, reminiscent of classical Kolmogorov hydrodynamic turbulence \citep{Coleman1968, M1982, Roberts1992}. However, the spectral index $\alpha$ is not a universal constant: PSP observations have revealed that $\alpha$ evolves with heliocentric distance, transitioning from values near $3/2$, consistent with Iroshnikov-Kraichnan magnetohydrodynamic (MHD) phenomenology, close to the Sun, toward the Kolmogorov value of $5/3$ at larger distances as the turbulence approaches a fully developed state \citep{Chen2020, Alberti2020, Shi2021, Zhao2022, Sch2022}. 

Classical Kolmogorov turbulence relies on the premise of a self-similar energy cascade, characterized by a uniform transfer rate mediated by space-filling, nonlinearly interacting structures \citep{Kolmogorov1941, Frisch1995}. In solar wind turbulence, however, this framework breaks down due to intermittency, a spatio-temporal clustering of energy transfer across scales that leads to deviations from self-similarity and anomalous scaling laws \citep[see, e.g.,][]{Burlaga1991a, Horbury1997a, Greco2008, Osman2012, Bruno2019}. Intermittency reflects the concentration of dissipation into a small-volume, fractally distributed subset of coherent structures, distinct from the surrounding bulk of random turbulent fluctuations \citep[e.g.,][]{Chhiber2020, Osman2012}. These structures originate either from coronal advection \citep[e.g.,][]{Borovsky2021} or from in-situ turbulent generation \citep[e.g.,][]{Veltri1999, Greco2012, Matthaeus2015}. Despite occupying only a minor fraction of the total spatial volume \citep{Osman2012, Sioulas2022b}, they host intense nonlinear processes, including magnetic reconnection and plasma instabilities, that dominate magnetic energy dissipation and drive localized plasma heating and particle acceleration \citep[see, e.g.,][]{Wu2013, Karimabadi2013, Tessein2013, Isliker2019, Bandyopadhyay2020, Lemoine2021}. 

The most fundamental approach to studying intermittency is through the analysis of the probability density functions (PDFs) of field increments across scales. Kolmogorov's refined similarity hypothesis (KRSH) links local averages of the energy dissipation rate to velocity field increments \citep{Kolmogorov1962, Obukhov1962}, implying that as smaller scales are examined, the PDFs of field increments diverge increasingly from a Gaussian distribution, developing progressively heavier tails \citep[e.g.,][]{Marsch1994, SorrisoValvo1999}. This multifractal behavior breaks the global scale invariance assumed in K41 theory, pointing instead to a local scale invariance in which turbulence is characterized by a continuous spectrum of fractal scalings. Solar wind observations \citep[e.g.,][]{Burlaga1993, Marsch1994, SorrisoValvo1999, Bruno2003, Kiyani2013, S2022, Cuesta2022a}, numerical simulations \citep[e.g.,][]{Biskamp1990, Politano1995, Wu2013, Wan2012, Wan2016}, and theoretical models \citep{Carbone1994, Politano1998} consistently reveal this scale-dependent non-Gaussianity in plasma turbulence. Intermittency signatures can be identified using several complementary analysis techniques, most of which examine higher-order moments of field increments to detect scale dependence and highlight departures from the self-similarity characteristic of non-intermittent systems. These include the estimation of anomalous scaling exponents of structure functions, which can be compared against multifractal intermittency models \citep[e.g.,][]{Burlaga1991a, Marsch1993, Horbury1997a, Kiyani2009, Kiyani2013, Alberti2020, Chhiber2021, S2022}; the evaluation of the scale-dependent kurtosis (SDK) or flatness \citep[e.g.,][]{Bruno2003, Wan2012, Chhiber2018, Chhiber2021, S2022, Cuesta2022a}; the analysis of PDFs of solar wind fluctuations through, for example, Castaing distribution fits, a log-normal superposition of Gaussians that captures the scale-dependent non-Gaussianity of increment PDFs \citep[e.g.,][]{Castaing1990, SorrisoValvo1999, SorrisoValvo2001, Pagel2003, Yang2010, Schmitt2024}; and the Partial Variance of Increments \citep[PVI;][]{Greco2008}, which identifies coherent structures through localized magnetic field gradients \citep[e.g.,][]{Veltri1999, Bruno1999, Greco2012, S2022}.

Intermittency has since been documented extensively throughout the heliosphere using a broad range of missions. The first systematic investigation of intermittency in solar wind turbulence was conducted by \citet{Burlaga1991a}, who identified anomalous scaling laws in bulk velocity structure functions using Voyager observations spanning both the injection and inertial ranges in the outer heliosphere \citep{Burlaga1991a, Burlaga1991b, Burlaga1991c}. In particular, studies in the outer heliosphere ($>1$~au) have relied primarily on Voyager \citep[e.g.,][]{Burlaga1995, Parashar2019, Cuesta2022a} and Ulysses \citep[e.g.,][]{Horbury1997b, Pagel2001, Pagel2003, Wawrzaszek2015, Wawrzaszek2019}, while the inner heliosphere has been investigated across a range of heliocentric distances using Helios \citep[0.3--1~au; e.g.,][]{Marsch1993, Marsch1994, SorrisoValvo1999, SorrisoValvo2001, Bruno2003, Cuesta2022a} and recently Parker Solar Probe \citep[PSP, down to $<0.1$~au; e.g.,][]{Alberti2020, Chhiber2021, S2022, Cuesta2022a}, as well as near-Earth and 1~au observations from ACE \citep[e.g.,][]{Greco2009, Wan2012, Osman2012} and multi-spacecraft measurements from MMS \citep[e.g.,][]{Chhiber2018} and Cluster \citep[e.g.,][]{Kiyani2009, Kiyani2013, Wan2012}. Since 2014, the heliocentric distance range of $1.38$--$1.67$~au has been covered by the Mars Atmosphere and Volatile EvolutioN (MAVEN) spacecraft \citep{Jakosky2015}. In the present work, we employ the SDK and the normalized scaling exponents of the structure functions under the extended self-similarity (ESS) hypothesis as complementary intermittency diagnostics, applied to in situ magnetic field observations from the MAVEN spacecraft.

Unmagnetized or weakly magnetized Solar System bodies, such as Mars, experience a direct interaction between the solar wind and the planetary atmosphere, including its exosphere, ionosphere, and crustal magnetic fields \citep{Acuna1998, Acuna1999}. In the Martian environment, the ionosphere and exosphere act as an obstacle to the incoming super-magnetosonic solar wind, forming a bow shock that separates the upstream undisturbed flow from the downstream shocked, decelerated, and heated plasma \citep{Mazelle2004}. The position, shape, and jump conditions of planetary bow shocks vary with upstream solar wind conditions and the specific nature of the solar wind \citep[e.g.,][]{Spreiter1980, Slavin1983, Russell1985}. Specifically, the Martian bow shock exhibits significant spatial variability and does not occupy a fixed position in space \citep{Trotignon2006, Hall2016, Halekas2017, Gruesbeck2018}. Beyond decelerating the incoming flow, the shock front reflects and accelerates a fraction of the incident particles back into the upstream region \citep{KR1995, Eastwood2005}. This backstreaming population interacts with the incident solar wind to excite plasma instabilities and generate upstream waves \citep[e.g.,][]{Gary1993, Burgess1997, Andres2025}, forming the foreshock, a magnetically connected upstream region characterized by these backstreaming particles and wave activity, which establishes a clear distinction between the pristine incoming solar wind and the shock-perturbed upstream environment.

In addition to these processes, the Martian exosphere extends beyond the bow shock \citep{Anderson1971, Anderson1974, Chaufray2008, Chaffin2015}, leading to the pickup of newly ionized exospheric protons by the solar wind flow and contributing to atmospheric escape \citep{Jakosky2015, Yamauchi2015}. This mass-loading process excites ultra-low frequency electromagnetic plasma waves known as proton cyclotron waves (PCWs), whose observed frequencies lie near the local proton cyclotron frequency in the spacecraft reference frame \citep{Russell1990, Brain2002, Mazelle2004, Wei2006, Romanelli2013, Romanelli2016, Romeo2021}. Despite their common designation, most PCWs do not correspond to the ion cyclotron mode but instead their name is associated with their spectral proximity to the local proton cyclotron frequency. Mars's marked orbital eccentricity, with heliocentric distance ranging from $1.38$~au at perihelion to $1.67$~au at aphelion, drives strong seasonal variability in the surrounding neutral and plasma environments. In particular, the PCW occurrence rate displays an approximate annual periodicity, peaking near perihelion \citep{Bertucci2013, Romanelli2013, Romanelli2016, Romanelli2024, Romeo2021}, with direct implications for the identification of pristine solar wind intervals in our dataset.

Over the past decade, MAVEN observations have motivated several studies of upstream solar wind turbulence near Mars. In particular, \citet{Ruhunusiri2017} characterized the magnetic field power spectra upstream of the Martian bow shock and inside the magnetosphere, identifying seasonal variability in the power-law index of magnetic fluctuations attributable to the annual modulation of PCW activity \citep{Ruhunusiri2017, Andres2020, Romanelli2022, Romanelli2024, Cheng2022, Zou2025, J2025}. \citet{Andres2020} provided the first estimate of the absolute incompressible energy cascade rate at MHD scales upstream of Mars, finding values of order $10^{-17}$~J~m$^{-3}$~s$^{-1}$, and showed that its probability distribution function varies with Mars's heliocentric distance and with the presence of PCWs. Expanding upon that work using more than five years of MAVEN data, \citet{Romanelli2022} confirmed the variability of the incompressible energy cascade rate with heliocentric distance and demonstrated that PCWs do not significantly alter its mean value. \citet{Romanelli2024} further investigated the dependence of the energy cascade rate on the total fluctuation energy and the cross-helicity of the solar wind, showing that magnetically dominated, outward-propagating Alfvénic fluctuations are the dominant turbulent component upstream of Mars. Using both MAVEN and Tianwen-1 magnetometer data, \citet{Zou2025} recently conducted a statistical survey of magnetic field power spectra upstream of Mars, characterizing the distribution of inertial-range spectral indices and the location of the spectral break frequency. To the best of our knowledge, however, the intermittency of solar wind turbulence in the Martian plasma environment has not yet been characterized. Many studies have investigated the radial evolution of solar wind intermittency, examining its dependence on heliocentric distance $R$, heliolatitude, and advection time $\tau_\mathrm{adv} = R/V_\mathrm{SW}$ \citep[see, e.g.,][]{Bruno2019, Wawrzaszek2021, S2022}, and have identified contrasting radial trends between the inner and outer heliosphere. The orbital eccentricity of Mars, combined with its location at $\sim 1.5$~au, places MAVEN in a transitional regime between these two domains, making it well-suited to probe the radial evolution of intermittency at heliocentric distances where the competing inner and outer heliosphere trends may coexist or cancel. 

In this work, we present the statistical study of the radial evolution of intermittency in the pristine solar wind upstream of Mars, based on 1045 sub-intervals from \maven\ spanning 2014--2019. To isolate pristine solar wind turbulence, intervals associated with PCWs or located within the Martian foreshock are excluded from the analysis. The paper is organized as follows. Section \ref{sec:data} describes the MAVEN data employed and the event selection criteria used to build the dataset. Section \ref{sec:methods} introduces the two intermittency diagnostics used in this study. Section \ref{sec:results} presents the results, followed by a discussion along with the conclusions, given in Section \ref{sec:discussion}.

\section{Data and Event Selection}
\label{sec:data}

\subsection{MAVEN Observations \& Event Selection}
\label{subsec:maven}

To investigate intermittency in the pristine solar wind upstream of Mars, we analyze five years of the MAVEN magnetometer (MAG) and Solar Wind Ion Analyzer (SWIA) data, spanning November 2014 to November 2019. MAVEN was launched in November 2013, entered Mars orbit in September 2014, and began science operations in November 2014 \citep{Jakosky2015}. The MAG instrument is a dual fluxgate magnetometer that provides vector magnetic field measurements at a 32 Hz cadence with an accuracy of $\sim 0.25$ nT \citep{Connerney2015}. Magnetic field components are presented in the Mars-centered Solar Orbital (MSO) coordinate system, in which the $\hat x$ axis points toward the Sun, $\hat z$ is perpendicular to Mars' orbital plane (toward ecliptic north), and $\hat y$ axis completes the right-handed system. The SWIA measures ion fluxes over an energy range of 25 $\mathrm{eV\:q^{-1}}$ to 25 $\mathrm{keV\:q^{-1}}$ across a field of view of $360^\circ \times 90^\circ$ \citep{Halekas2015}. We use onboard-computed solar wind proton moments data, density and velocity at 4 s cadence, the latter field also presented in MSO coordinates. These moments assume that all detected ions are protons, a valid approximation for the pristine solar wind \citep{Halekas2017}.

\begin{figure}[ht]
    \centering
    \includegraphics[width=1\textwidth]{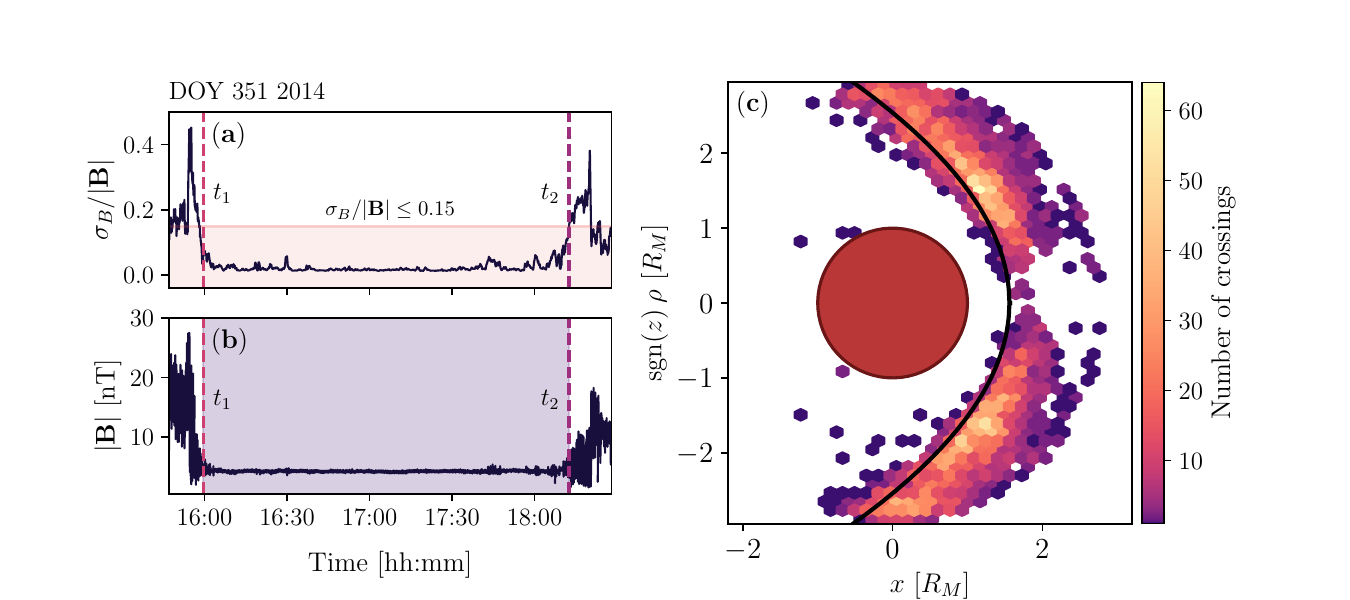}
    \caption{Illustration of the interval selection procedure. (a) Time series of the normalized magnetic field fluctuations $\sigma_B/|{\bf B}|$, computed over 40 s windows, for a representative upstream interval on 17 December 2014. The horizontal dashed line marks the selection threshold $\sigma_B/|{\bf B}|=0.15$ \citep{Halekas2017}. The vertical dashed lines indicates the reported bow shock crossing $t_1$ \citep{Fruchtman2023} and the estimated crossing $t_2$ by applying the selection criterion. 
    (b) Verification of the final upstream interval using magnetic field magnitude. Shaded region shows the final identified interval, between two bow shock crossings. 
    (c) Spatial distribution of bow shock crossings for all identified upstream intervals, shown in the MSO cylindrical plane, normalized by the Martian radius $R_M$. The black curve shows the nominal bow shock model of \citet{Gruesbeck2018}.}
    \label{fig:eventSelection}
\end{figure}

To identify pristine solar wind intervals upstream of Mars, we applied a set of sequential selection criteria. We used the crossings catalog in \citet{Fruchtman2023}, which was constructed by applying  automatic detection algorithms to MAVEN observations between November 2014 and November 2019 yielding 3844 single crossings. Since not all reported crossings appear as consecutive pairs, the catalog was supplemented by  estimating the unidentified partner crossing in each case. Following \citet{Halekas2017}, we identified pristine solar wind intervals by requiring that the normalized magnetic field fluctuations satisfy $\sigma_B/|{\bf B}| \leq 0.15$, computed over overlapping 40 s windows. This condition was used to locate the second bow shock crossing of each pair, thereby defining the upstream interval between consecutive crossings. Figures \ref{fig:eventSelection}(a) and \ref{fig:eventSelection}(b) illustrate the procedure for a representative interval on 2014 December 17 (15:59:36 UT), where $t_1$ denotes the reported crossing \citep{Fruchtman2023} and $t_2$ the estimated crossing.

We note that \citet{Halekas2017} additionally imposed criteria based on plasma moments and spacecraft altitude. These were not adopted here, as our selection relies only on the magnetic field fluctuation condition. To assess the accuracy of our reduced criterion, we applied it to a subset of 1178 consecutive reported crossing pairs and compared the estimated crossings with the catalog values, obtaining an agreement rate of 97.9\%. As a qualitative cross-check, Figure \ref{fig:eventSelection}(c) shows the spatial distribution of the identified bow shock crossings in the MSO plane ($x$ versus $\rho=\sqrt{y^2+z^2}$), expressed in units of Martian radius $R_M$. The mean bow shock model is shown for reference \citep{Trotignon2006, Gruesbeck2018}. The small number of crossings located well inside the nominal downstream region is consistent with the quantitative accuracy result above, as well as with the known intrinsic variability of the Martian bow shock \citep{Hall2016, Gruesbeck2018, Garnier2022}. It is worth noting that, in order to avoid contamination by magnetosheath plasma, these few events where the criterion failed were excluded from the final dataset.

Once the upstream intervals were identified, the magnetic field and plasma data were divided into non-overlapping 90~min sub-intervals. The upstream interval length distribution has a mean of approximately 100~min; the chosen duration therefore ensures a statistically meaningful number of sub-intervals while guaranteeing that each contains at least one correlation time of the turbulent fluctuations \citep{Matthaeus2016}. A second filter was then applied to exclude sub-intervals magnetically connected to the Martian bow shock foreshock. Following previous studies \citep{A2015, Andres2025, R2021}, we used a geometric criterion based on the mean magnetic field direction. Each 90-minute sub-interval was divided into nine 10-minute windows. For each window, the mean magnetic field vector was projected from the spacecraft position along the field line, and the window was considered magnetically connected if this line intersected the mean bow shock surface \citep{Gruesbeck2018}. A sub-interval was classified as a foreshock event, and excluded, when the majority of its windows were magnetically connected to the shock. Otherwise, it was classified as a solar wind event. In total, 67\% of the sub-intervals from the previous step passed this filter.


Finally, the remaining sub-intervals were filtered for the presence of PCW activity. These waves are present in the Martian upstream environment and can contaminate higher-order turbulence statistics if not removed \citep{Romanelli2016, Andres2020, Romeo2021}. Following the methodology of these works, we computed the power spectral density (PSD) of the magnetic field component perpendicular to the mean magnetic field, PSD($B_{\perp}$), using Welch's method. A sub-interval was flagged as containing PCWs when PSD($B_{\perp}$) exhibited a spectral peak near the local proton cyclotron frequency $f_{ci}$ that exceeds the power level of both adjacent frequency bands. This step reduced the data set to a sample of 1045 pristine solar wind sub-intervals.

\subsection{Solar Wind Radial Evolution Effect}

Mars has one of the most eccentric orbits in the Solar System, with a heliocentric distance ranging from 1.38 au at perihelion to 1.67 au at aphelion. To investigate this natural variability, the set of pristine solar wind sub-intervals was subdivided into two groups according to the heliocentric distance of Mars at the time of each event: sub-intervals near perihelion and sub-intervals near aphelion. Heliocentric distances were computed using the  \href{https://rhodesmill.org/skyfield/}{Skyfield} library, which interpolates high-precision JPL ephemerides to evaluate the position of Mars relative to the Sun from Earth-based calendar dates. 

Due to solar wind expansion, the mean proton density decreases as $\langle n_p\rangle \sim R^{-2}$, which implies that the mean ion inertial length $\langle d_i \rangle$ scales linearly with heliocentric distance, $\langle d_i\rangle \sim R$ \citep{Cuesta2022}. Simultaneously, the PDFs of magnetic field increments develop progressively non-Gaussian tails at smaller spatial scales \citep{Bruno2013}. As a consequence, computing intermittency diagnostics at a fixed lag across different heliocentric distances is equivalent to sampling progressively different physical scales, which combines the radial evolution of intermittency with a scale dependence. To isolate the intrinsic radial evolution at a constant physical scale, spatial scales must be normalized by a physically relevant plasma parameter.

To this end, temporal lags were first converted to spatial scales via Taylor's frozen-in hypothesis \citep{Taylor1938},
\begin{equation}
    \ell=V_{\text{SW}}\:\tau \:,
\end{equation}
where $V_{\text{SW}}$ is the solar wind bulk speed and $\tau$ is the temporal lag. The validity of this approximation requires that the bulk flow velocity greatly exceeds the characteristic MHD wave mode speeds, a condition quantified by the Alfvén Mach number $M_A = V_{\text{SW}}/V_A$, where $V_A = B_0/\sqrt{\mu_0\rho}$ is the Alfvén speed and $\mu_0$ is the magnetic permeability. For the present data set, $M_A \sim 10$ for the vast majority of sub-intervals, confirming that Taylor's hypothesis is well satisfied.

For each sub-interval, the ion inertial length was computed and used to normalize the spatial scales. It is defined as
\begin{equation}
    d_i = \frac{c}{\omega_{pi}} = 228\cdot\langle n_p \rangle^{-1/2} \;\;[\mathrm{km}],
    \label{eq:di}
\end{equation}
where $c$ is the speed of light, $\omega_{pi}$ is the proton plasma frequency, and $\langle n_p \rangle$ is the mean proton number density for each sub-interval, computed from SWIA plasma moments in units of $\mathrm{cm}^{-3}$. The ion inertial length marks the transition between the MHD inertial range and the dispersive sub-ion range \citep[e.g.,][]{A2014, F2015, H2021, Sa2023}, making it the natural normalization scale for intermittency diagnostics. Since this work focuses on intermittency within the inertial range, the analysis covers scales from $20\,d_i$ to $1000\,d_i$, divided into two subranges: R1 ($20\,d_i$--$100\,d_i$), corresponding to scales near the transition region between the inertial and sub-ion ranges \citep{B2020}; and R2 ($100\,d_i$--$1000\,d_i$), corresponding to scales well within the MHD inertial range. Scales larger than $1000\,d_i$ are excluded due to the finite duration of the 90~min sub-intervals.

\section{Intermittency Diagnostics}
\label{sec:methods}

In a turbulent flow, nonlinear interactions drive the transfer of energy across different spatial scales, leading to the formation of localized, coherent structures in space and time. Intermittency refers to the non-uniform spatial distribution of these structures and of the associated energy dissipation, a distinctive feature of turbulent dynamics \citep{Frisch1995}. Statistically, intermittency manifests as a progressive deviation from Gaussianity at smaller spatial scales: the PDFs of magnetic field increments,
\begin{equation}
    \delta B_i(t, \tau) = B_i(t+\tau) - B_i(t) \quad i=x, y, z
\end{equation}
develop increasingly heavy tails as the lag $\tau$ decreases. The temporal lag $\tau$ defines the scale of the increment and can be converted to spatial scale $\ell$ via Taylor's frozen in hypothesis \citep{Taylor1938}. 

\subsection{Scaling Exponents}

A standard approach to quantifying intermittency is through the high-order statistical moments of the magnetic field increments. Since moments of order $p > 2$ are strongly sensitive to extreme values and localized structures, they provide a sensitive measure of the non-uniform spatial distribution of energy. The $p$th-order structure function is defined as
\begin{equation}
    S_p(\ell)=\left\langle |\delta \mathbf{B}(t,\ell)|^p \right\rangle,
\end{equation}
where $|\delta \mathbf{B}(t,\ell)|=\left(\sum_i \delta B_i^2\right)^{1/2}$ is the magnitude of the magnetic field increment, and $\langle\cdot\rangle$ denotes an ensemble average. Under ergodicity hypothesis, this ensemble average is replaced by a time average over the signal of $N=172800$ samples. Within the inertial range, the structure functions are expected to scale as power laws, $S_p(\ell)\sim\ell^{\zeta(p)}$, where $\zeta(p)$ are the scaling exponents. Under the assumptions of local homogeneity and isotropy, with a constant mean energy dissipation rate $\langle\epsilon\rangle$ in the inertial range, both Kolmogorov's K41 theory \citep{Kolmogorov1941} and the Iroshnikov-Kraichnan MHD model \citep{Iroshnikov1964} predict a linear scaling in fully developed turbulence. 

This self-similarity prediction was subsequently challenged \citep{Kolmogorov1962, Obukhov1962} on the grounds that the energy dissipation rate $\epsilon$ is not a global constant but a spatially fluctuating quantity. When $\epsilon$ depends statistically on the scale $\ell$ of the eddies responsible for the energy transfer ($\epsilon\to\langle\epsilon_\ell\rangle$), the structure function becomes
\begin{equation}
    S_p(\ell) \sim \langle \epsilon_\ell^{\:p/3}\rangle\: \ell^{\:p/3}.
\end{equation}
Because $\epsilon_\ell$ is non-uniform, the exponent cannot commute with the averaging operation. Expressing $\langle\epsilon_\ell^{p/3}\rangle$ through a scaling relation with $\ell$ yields
\begin{equation}
    S_p(\ell)\sim \ell^{\:\zeta(p)},
\end{equation}
where $\zeta(p)$ is generally a non-linear function of $p$. A departure from the linear K41 prediction therefore implies a loss of global self-similarity and the onset of multi-fractal, intermittent statistics.

A practical difficulty arises when the turbulence is not fully developed or when finite-size effects limit the available scaling range, since the direct power-law scaling $S_p \sim \ell^{\zeta(p)}$ may not be cleanly observable. In such cases, the ESS framework \citep{Benzi1993} offers an alternative: rather than evaluating $S_p$ against $\ell$ directly, one examines its scaling relative to a reference structure function of order $q$:
\begin{equation}
    S_p(\ell) \sim S_q(\ell)^{\zeta(p)/\zeta(q)}.
\end{equation}
The ratio $\zeta(p)/\zeta(q)$ can be recovered as the slope of $\log S_p$ vs $\log S_q$, independently of whether $S_q$ itself follows a clean power law in $\ell$. In this work, we adopt $q=3$, so $\zeta(p)/\zeta(3)$ is directly comparable to the K41 prediction $p/3$. 

\subsection{Scale-dependent Kurtosis}
\label{subsec:SDK}

In an intermittent turbulent field, intense, spatially localized structures carrying strong gradients occupy a progressively smaller fraction of the volume as the scale $\ell$ decreases. Statistically, this manifests as a growing departure of the PDF of magnetic field increments from a Gaussian distribution at smaller scales, reflected in the scale dependence of higher-order moments. The scale-dependent kurtosis (SDK) quantifies this behavior through the ratio
\begin{equation}\label{eq:SDK}
    \kappa(\ell)\equiv\frac{S_4(\ell)}{[S_2(\ell)]^2}.
\end{equation}
Physically, $\kappa(\ell)$ is inversely related to the filling fraction $F(\ell)$ of coherent structures at scale $\ell$, such that $\kappa(\ell) \sim 1/F(\ell)$ \citep{Frisch1995}. An increase in $\kappa(\ell)$ with decreasing $\ell$ therefore implies that active  structures occupy an ever-smaller fraction of the volume while concentrating increasingly intense fluctuations, a clear signature of intermittency. Accordingly, intermittency in a time series is identified by an increasing SDK toward smaller scales, and a steeper growth rate indicates a higher degree of intermittency when comparing different datasets.

Importantly, neither purely Gaussian nor self-similar (monofractal) signals are classified as intermittent under this framework. For a Gaussian random process, $\kappa(\ell)=3$ at all scales by construction. For a field with self-similar increments scaling as $\delta B_\ell \sim \ell^h$ with a unique exponent $h$, a rescaling $\ell\to\lambda\ell$ transforms the increment as $\delta B_{\lambda\ell} \sim \lambda^h \delta B_\ell$. Substituting into Eq.~(\ref{eq:SDK}), both the numerator $S_4 \propto \langle|\delta B_\ell|^4\rangle$ and the denominator $[S_2]^2 \propto \langle|\delta B_\ell|^2\rangle^2$ scale identically as $\lambda^{4h}$, so the ratio $\kappa(\ell)$ is unchanged. Consequently, when $\kappa(\ell)$ fluctuates around a constant value different from 3, the fluctuations are self-similar (monofractal) but non-Gaussian, usually called super-Gaussian, and are not considered intermittent \citep{Frisch1995}. In this work, since the SDK is computed from vector increments, its Gaussian reference lies between $5/3$ and $3$ depending on the variance anisotropy of the fluctuations. To verify this, we generated phase-randomized surrogates from a set of randomly selected sub-intervals, which keep the power spectrum and variance anisotropy but remove the phase coherence responsible for intermittency. Given that their kurtosis falls within this range, we adopt the upper limit, $\kappa=3$, as a Gaussian reference.

\section{Results}
\label{sec:results}

\subsection{Dataset Temporal Distributions}
\label{subsec:dataset}

\begin{figure}[ht]
    \centering
    \includegraphics[width=\textwidth]{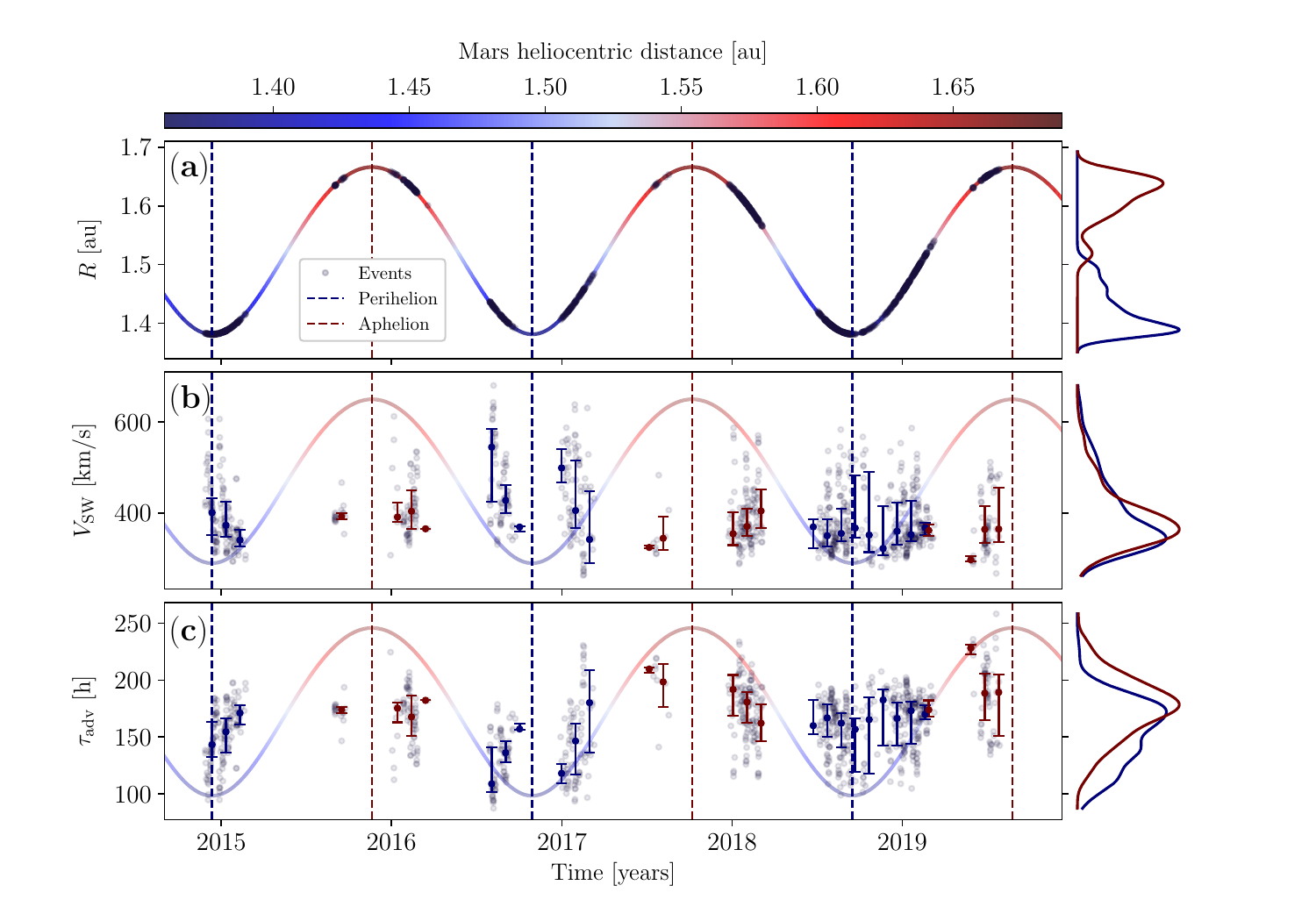}
    \caption{Temporal distribution of (a) heliocentric distance $R$, (b) mean solar wind speed $V_{\mathrm{SW}}$, and (c) solar wind advection time $\tau_{\mathrm{adv}} = R/V_\mathrm{SW}$ for the identified 90 min pristine solar wind events (gray circles). Vertical blue and red dashed lines indicate Martian perihelia and aphelia, respectively. Filled circles with vertical bars show the median and interquartile range within 30 day bins for events near perihelion (blue) and aphelion (red). The solid curve shows the Martian heliocentric distance as a function of time, colored according to $R$ (blue:perihelion, red:aphelion). Marginal kernel density estimates for the perihelion and aphelion subsets are shown to the right of each panel.}
    \label{fig:dataset}
\end{figure}

Between November 2014 and November 2019, 1045 pristine solar wind sub-intervals with simultaneous MAG and SWIA data were identified following the selection criteria described in Section~\ref{sec:data}. Figure~\ref{fig:dataset}(a) shows the heliocentric distance of each identified 90 min event as a function of time, with the Martian orbital distance for reference. Gaps in the event distribution reflect periods during which MAVEN was not in the upstream solar wind or the instruments were not operating \citep[see, e.g.,][]{Romeo2021}. As a consequence, the event distribution is non-uniform in heliocentric distance $R$: sub-intervals cluster near perihelion ($R\sim1.38$~au) and aphelion ($R\sim1.67$~au), motivating the two group classification adopted in this work. 

Figure~\ref{fig:dataset}(b) shows the mean solar wind speed $V_{\text{SW}}$ of each event as a function of time. Binned medians and interquartile ranges within 30-day windows are shown separately for the perihelion and aphelion groups. Despite the clear separation in heliocentric distance between the two groups, $V_{\mathrm{SW}}$ spans a broadly similar range in both, consistent with the known weak radial dependence of the solar wind speed in the inner heliosphere \citep{Verscharen2019}. In addition, 90\% of the events in our dataset have bulk velocities below 500~km~s$^{-1}$.

The solar wind advection time, $\tau_{\mathrm{adv}} = R/V_{\mathrm{SW}}$ where $R$ is expressed in km and $V_{\mathrm{SW}}$ in km s$^{-1}$, yielding $\tau_{\mathrm{adv}}$ in seconds (converted to hours for display), is shown in Figure~\ref{fig:dataset}(c). Although $\tau_{\mathrm{adv}}$ scales linearly with $R$ at a fixed $V_{\mathrm{SW}}$, no strong clustering is evident in its distribution, in contrast to the clear separation seen in $R$. This is a direct consequence of the variability in $V_{\mathrm{SW}}$: since $\tau_{\mathrm{adv}}$ depends on  both $R$ and $V_{\mathrm{SW}}$, fluctuations in speed partially suppress the distance driven trend. Nevertheless, a slight increase in the $\tau_{\mathrm{adv}}$ with heliocentric distance is discernible, and a statistically meaningful separation between the two groups is visible in the marginal distributions shown to the right.

\subsection{Case Study}
\label{subsec:casestudy}

\begin{figure}[ht]
    \centering
    \includegraphics[width=0.8\textwidth]{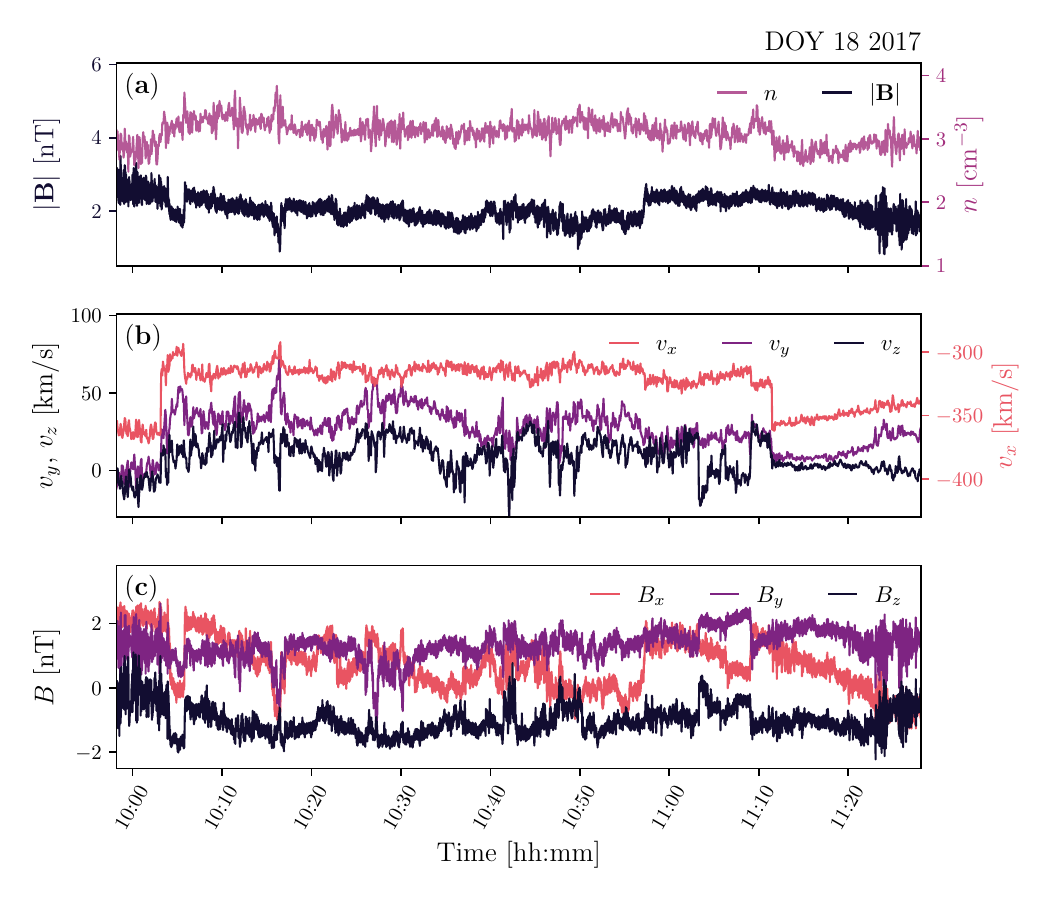}
    \caption{MAVEN observations of a representative pristine solar wind event on 18 January 2017 (09:58 UT - 11:28 UT). (a) Magnetic field magnitude $|\mathbf{B}|$ (black, left axis) and proton number density $n_p$ (purple, right axis). (b)~Solar wind velocity components $v_x$ (right axis) and $v_y$, $v_z$ (left axis) in MSO coordinates. (c)~Magnetic field components $B_x$, $B_y$, $B_z$ in MSO coordinates. The interval has mean solar wind speed $\langle V_\mathrm{SW} \rangle \sim 326 $~km~s$^{-1}$, ion inertial length $d_i \sim 130$~km, and advection time $\tau_\mathrm{adv} \sim 182 $~hr. }
    \label{fig:timeSeries}
\end{figure}

Figure \ref{fig:timeSeries} shows a representative pristine solar wind sub-interval observed by MAVEN on 2017 January 18 (09:58 UT - 11:28 UT, day of the year 18). Panel (a) displays the magnetic field magnitude $|{\bf B}|$ and the onboard-computed proton number density $n_p$, panel (b) shows the MSO components of the solar wind velocity, and panel (c) shows the MSO components of the magnetic field. The sub-interval is characterized by a smooth, quasi-steady bulk flow ($v_x\sim-340$ km s$^{-1}$), a low amplitude magnetic field ($|{\bf B}|\sim2$ nT), and a proton density ($n_p\sim3$ cm$^{-3}$), consistent with typical pristine solar wind conditions at $\sim1.5$ au. 

\begin{figure}[ht]
    \centering
    \includegraphics[width=0.8\textwidth]{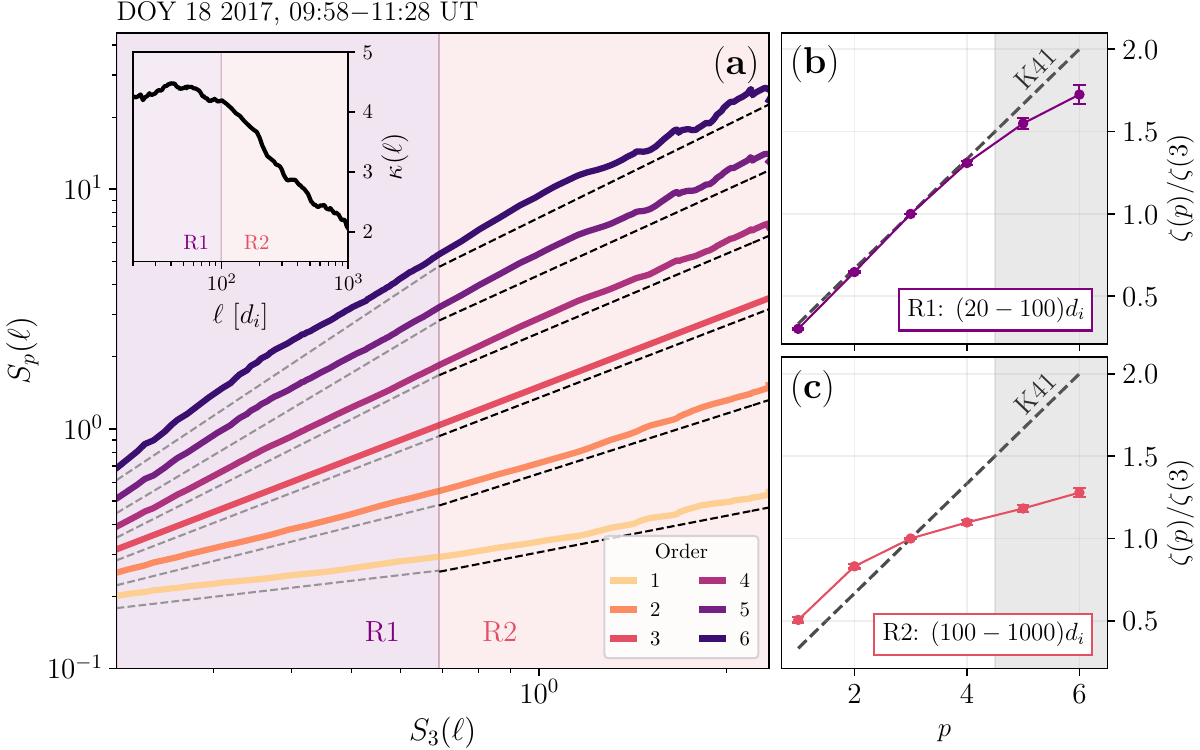}
    \caption{Higher-order statistics of magnetic field fluctuations for the pristine solar wind event on 18~January 2017 (09:58--11:28~UT). (a)~Structure functions $S_p(\ell)$ of orders $p = 1$--$6$ plotted against the third-order structure function $S_3(\ell)$ in log-log space (ESS representation). Curves have been shifted vertically by an arbitrary constant for visual clarity; only the slopes carry physical meaning. The purple and pink shaded regions indicate the R1 ($20$--$100\,d_i$) and R2 ($100$--$1000\,d_i$) sub-ranges, respectively. Inset: scale-dependent kurtosis $\kappa(\ell)$ as a function of spatial lag $\ell$ in units of $d_i$. (b)~and~(c)~Normalized scaling exponents $\zeta(p)/\zeta(3)$ as a function of moment order $p$ for R1 and R2, respectively. Error bars indicate the standard error of the mean estimated from repeated regressions over sub-windows of the scaling range. The dashed gray line shows the K41 prediction $\zeta(p)/\zeta(3) = p/3$. The gray shaded region marks moments of order $p > 4$, where statistical reliability is limited by finite sample size.}
    \label{fig:caseStudy}
\end{figure}

The intermittency properties of this sub-interval were characterized using two complementary higher-order statistical diagnostics applied to the magnetic field vector increments $\delta{\bf B}(\ell)$. First, the scale-dependent kurtosis was estimated as the ratio of the fourth-order to the square of the second-order structure function of the magnetic field vector increments \citep{Frisch1995, S2022}. Second, power-law fits were applied to each $p$th-order structure function ($p=1,\cdots,6$) within the two inertial-range sub-ranges defined in Section~\ref{sec:data}:  R1 ($20$--$100\:d_i$) and R2 ($100$--$1000\:d_i$). Under the ESS hypothesis, $S_p(\ell)$ was regressed against $S_3(\ell)$ rather than against $\ell$ directly, yielding normalized scaling exponents $\zeta(p)/\zeta(3)$. Uncertainties in $\zeta(p)/\zeta(3)$ were estimated from the spread obtained by repeating the regression over multiple sub-windows within each scaling range. The results are shown in Figure~\ref{fig:caseStudy}.

Panel (a) of Figure~\ref{fig:caseStudy} shows the structure functions $S_p(\ell)$ plotted against $S_3(\ell)$ in log-log scales for orders $p=1,\cdots,6$. The inset shows the corresponding SDK, $\kappa(\ell)$, as a function of scale $\ell$ in units of $d_i$, with the R1 and R2 subranges indicated. The right panels show the  normalized scaling exponents $\zeta(p)/\zeta(3)$ as a function of order $p$ for R1 (top) and R2 (bottom), together with the K41 prediction $\zeta(p)/\zeta(3) = p/3$. Within R1 ($20$--$100\,d_i$), the SDK remains approximately constant a value above 3, indicating non-Gaussian but self-similar fluctuations. Since $\kappa(\ell)$ does not grow with decreasing scale, the fluctuations in this sub-range are not considered intermittent \citep{Frisch1995}. Consistently, the normalized scaling exponents in the upper right panel follow an approximately linear dependence on $p$, closely tracking the K41 prediction, indicative of monofractal scaling. Within R2 ($100$--$1000\,d_i$), the behavior changes qualitatively. The SDK increases toward smaller scales, and the normalized scaling exponents in the lower panel display a pronounced concave, non-linear dependence on $p$ that falls well below the K41 line, a hallmark of multifractal, intermittent fluctuations \citep{S2022}. The two diagnostics are therefore mutually consistent and together establish the intermittent character of the magnetic field fluctuations within the MHD inertial range for this event.

The statistical reliability of higher-order moments is fundamentally limited by sample size. Following \citet{DudokdeWit2013}, the maximum reliably estimated order is $q_{\mathrm{max}} \sim \log(N) - 1$, where $N$ is the number of samples. For 90 min sub-intervals sampled at 32 Hz, $N = 172800$, giving $q_{\mathrm{max}} \approx 4$. Moments of order $p>4$ are therefore subject to statistical bias, and the corresponding scaling exponents should be interpreted with caution. A gray shaded region in panels~(b) and~(c) of Figure~\ref{fig:caseStudy} marks this unreliable regime.

\subsection{Statistical Analysis: Radial Evolution of Intermittency}
\label{subsec:stat_results}

The procedure described in Section~\ref{subsec:casestudy} was applied to the full dataset of 1045 sub-intervals to perform a statistical analysis of the radial evolution of intermittency. Following the methodology outlined in Section~\ref{sec:methods}, sub-intervals were grouped into bins of heliocentric distance (bin size $\Delta R = 0.03$~au) and averaged within each bin. Based on the temporal distributions shown in Figure~\ref{fig:dataset}, events near perihelion span $1.38$--$1.51$~au and events near aphelion span $1.56$--$1.67$~au. The intermediate gap ($1.51$--$1.56$~au) corresponds to a region of data scarcity where statistical reliability is low. Bins containing fewer than 30 sub-intervals were discarded; the number of events per bin therefore varies according to the underlying interval distribution.

\begin{figure}[ht]
    \centering
    \includegraphics[width=0.8\textwidth]{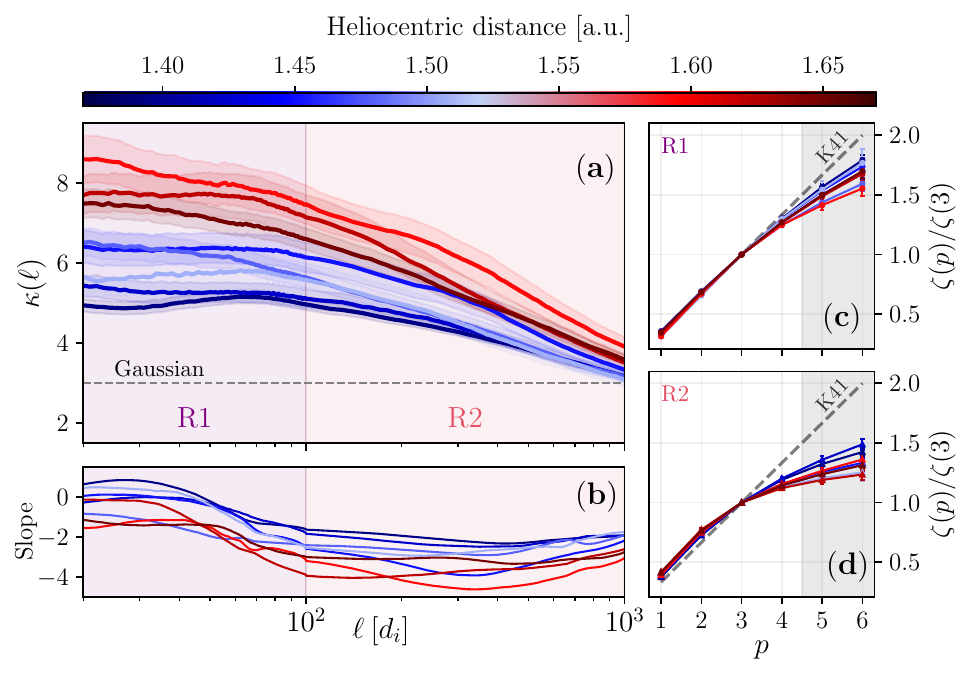}
    \caption{Statistical results showing the evolution of intermittency with heliocentric distance across two spatial ranges: R1 ($20$--$100\,d_i$; purple) and R2 ($100$--$1000\,d_i$; pink). (a)~Scale-dependent kurtosis $\kappa(\ell)$ as a function of spatial lag $\ell$ in units of $d_i$. Shaded error bands indicate the standard error of the mean. (b)~Slope of the SDK, obtained by linear regression of $\kappa(\ell)$ versus $\log_{10}\ell$ over sliding windows. (c)~Normalized scaling exponents $\zeta(p)/\zeta(3)$ in R1 and (d)~in R2, as a function of moment order $p$. Each curve represents the mean over sub-intervals within the same heliocentric distance bin (bin size $\Delta R = 0.03$~au). The dashed gray line indicates the K41 prediction $\zeta(p)/\zeta(3) = p/3$. The gray shaded region marks moment orders $p > 4$, where statistical reliability is limited by finite sample size.}
    \label{fig:results_helio}
\end{figure}

Figure~\ref{fig:results_helio}(a) shows the scale-dependent kurtosis $\kappa(\ell)$ as a function of spatial lag $\ell$, averaged over sub-intervals within each heliocentric distance bin. Shaded error bands indicate the standard error of the mean, $\sigma/\sqrt{N}$, where $\sigma$ is the standard deviation and $N$ is the number of sub-intervals in each bin. A horizontal dashed gray line marks the Gaussian reference value $\kappa=3$. The two subranges of interest are highlighted: R1 ($20$--$100\,d_i$; purple) and R2 ($100$--$1000\,d_i$; pink). Regardless of heliocentric distance, $\kappa(\ell)$ increases monotonically with decreasing scale across the full range of inertial scales considered, consistent with intermittent behavior. However, the rate of increase varies between subranges: in R1, the kurtosis grows slowly with decreasing scale, whereas in R2 it grows more steeply. To quantify this scale dependence, Figure~\ref{fig:results_helio}(b) shows the SDK slope as a function of scale, computed via linear regression over sliding windows in $\kappa(\ell)$ versus $\log_{10}(\ell)$. The lower absolute slope values in R1 and higher absolute values in R2 confirm that intermittency is weaker near the transition region and strengthens deeper within the MHD inertial range.

Figures~\ref{fig:results_helio}(c) and (d) show the normalized scaling exponents $\zeta(p)/\zeta(3)$ as a function of moment order $p$, obtained from power-law regressions of $S_p(\ell)$ against $S_3(\ell)$ within R1 and R2 respectively, for each heliocentric distance bin. The K41 prediction $\zeta(p)/\zeta(3) = p/3$ is shown as a dashed gray line for reference. Uncertainty bars represent the standard error of the mean across sub-intervals within each bin. The gray shaded region marks moment orders $p > 4$, where statistical reliability is limited by the finite sample size \citep{DudokdeWit2013}. In R1, the normalized scaling exponents exhibit only a small deviation from linear scaling across all heliocentric distance bins, with no discernible systematic trend with $R$. The deviations become more pronounced at higher-order moments, consistent with the reduced statistical reliability in that regime. In R2, the scaling exponents display a pronounced concave, nonlinear dependence on $p$ that deviates significantly from the K41 prediction, indicating that inertial-range fluctuations exhibit a clear multifractal character. These findings are in qualitative agreement with the SDK results: the weak scale dependence of $\kappa(\ell)$ in R1 is consistent with the near-linear scaling exponents in that subrange, while the steeper SDK growth in R2 corresponds to the pronounced concavity of $\zeta(p)/\zeta(3)$.

Moreover, a systematic trend with heliocentric distance emerges from the SDK analysis: sub-intervals near aphelion ($1.56$--$1.67$~au) exhibit consistently higher kurtosis values across all scales compared to those near perihelion ($1.38$--$1.51$~au), with the separation between the two subgroups being particularly pronounced in R1. At larger inertial-range scales (R2), the SDK curves converge toward near-Gaussian values, with the difference between subgroups diminishing. This scale-dependent convergence implies that the aphelion enhancement in non-Gaussianity is concentrated near the transition region and weakens deeper within the MHD inertial range. The SDK slopes in R1 corroborate this picture: the aphelion subgroup displays systematically higher absolute slope values than the perihelion subgroup, indicating a steeper growth of kurtosis with decreasing scale and therefore a stronger intermittent character at transition-region scales for intervals observed at larger heliocentric distances. In contrast, the normalized scaling exponents in Figures~\ref{fig:results_helio}(c) and (d) show no clear systematic trend with heliocentric distance in either subrange, a discrepancy that is discussed in Section~\ref{sec:discussion}. Our findings indicate that non-Gaussianity increases with heliocentric distance in the SDK analysis; however, no definitive trend can be established for the evolution of intermittency as characterized by the scaling exponents, and the radial range covered ($\Delta R \approx 0.3$~au) may be insufficient to resolve a statistically robust global trend. 

\begin{figure}[ht]
    \centering
    \includegraphics[width=0.8\textwidth]{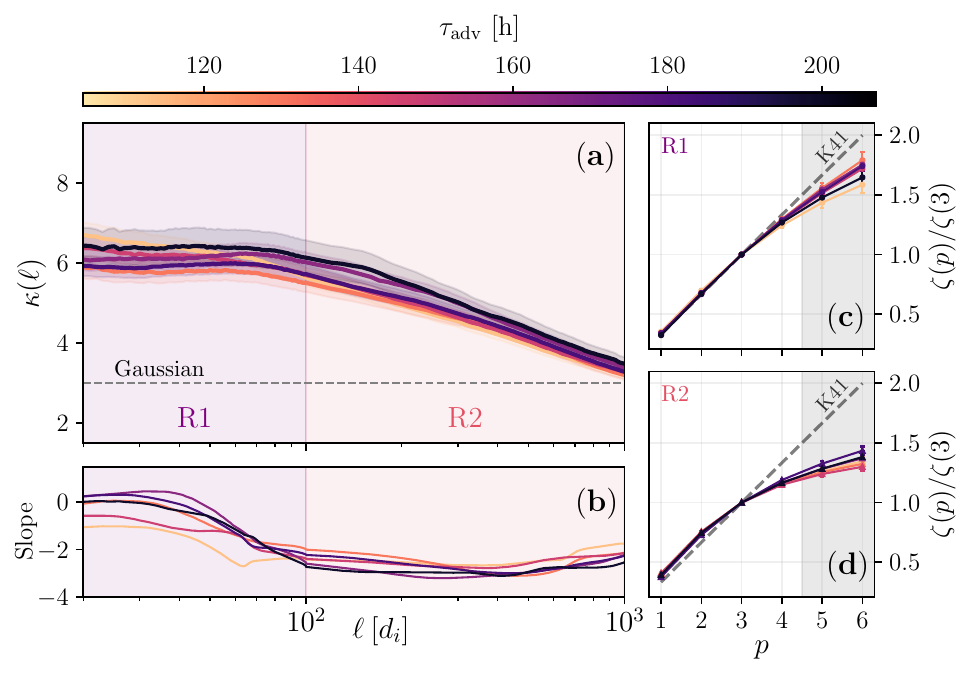}
    \caption{Same as Figure~\ref{fig:results_helio} but for the evolution of intermittency with solar wind advection time $\tau_\mathrm{adv}$. Each curve represents the mean over sub-intervals within the same advection time bin (bin size $\Delta\tau_\mathrm{adv} = 17$~hr).}
    \label{fig:results_tau}
\end{figure}

To account for the effect of solar wind velocity on the radial evolution of intermittency, the analysis was repeated using the advection time $\tau_\mathrm{adv}$ as the ordering parameter. Following the same methodology as for the heliocentric distance analysis, sub-intervals were averaged within bins of $\Delta\tau_\mathrm{adv} = 17$~hr. As shown in Section~\ref{subsec:dataset}, the advection time distribution does not exhibit the clear bimodal clustering observed in heliocentric distance, and consequently no clean separation between perihelion and aphelion subgroups emerges. Figure~\ref{fig:results_tau} shows the statistical results for the evolution of intermittency with $\tau_\mathrm{adv}$, with panels equivalent to those in Figure~\ref{fig:results_helio}: (a) the SDK as a function of spatial lag, (b) the SDK slope, and the normalized scaling exponents $\zeta(p)/\zeta(3)$ in (c) R1 and (d) R2.

The overall results for the advection time analysis are in qualitative agreement with those obtained for the heliocentric distance. In R1, the SDK exhibits minimal scale dependence, with only a slight increase in kurtosis toward smaller scales and correspondingly low absolute slope values. In R2, the kurtosis growth is markedly steeper, as reflected in the higher absolute slope values relative to R1, indicating a strengthening of intermittency deeper within the MHD inertial range. These findings are consistent with the heliocentric distance results and confirm that the scale-dependent hierarchy, monofractal-like behavior in R1 and multifractal intermittency in R2, is robust across both ordering parameters. This scale-dependent hierarchy is also reflected in the normalized scaling exponents: in R1, only a small, nearly linear deviation from K41 is observed across all advection time bins, whereas in R2 a pronounced concave scaling confirms the multifractal character of the inertial-range fluctuations regardless of the ordering parameter used.

In contrast to the results obtained with heliocentric distance, no systematic trend with $\tau_\mathrm{adv}$ is apparent in either the SDK or the normalized scaling exponents: all curves exhibit similar global behavior and converge within the error bands across the full range of advection times considered. This absence of a radial signal is consistent with the findings of Section~\ref{subsec:dataset}, where the lack of strong clustering in the $\tau_\mathrm{adv}$ distribution precludes a clean separation between subgroups. The contrasting behavior between the $R$-ordered and $\tau_\mathrm{adv}$-ordered analyses suggests that heliocentric distance, rather than advection time, is the variable that better orders the intermittency properties of the intervals in this dataset. This result is not unexpected: since $V_\mathrm{SW}$ varies only weakly with $R$ in the dataset (Section~\ref{subsec:dataset}), the variability introduced by $V_\mathrm{SW}$ into $\tau_\mathrm{adv}$ partially scrambles the distance ordering, reducing the separation between subgroups and suppressing any radial trend that would otherwise be visible. The observed dependence on $R$ but not on $\tau_\mathrm{adv}$ is therefore consistent with a signal that is driven primarily by the change in heliocentric distance itself, through its effect on plasma parameters such as $d_i$, $n_p$, and $|\mathbf{B}|$, rather than by the elapsed travel time of the solar wind from the Sun.

\section{Discussion and conclusions}
\label{sec:discussion}

Using over five years of MAG and SWIA data from the MAVEN spacecraft, we have investigated the radial dependence of solar wind intermittency in the Martian upstream region, covering heliocentric distances from $1.38$~au to $1.67$~au. Intermittency was quantified via the SDK and, complementarily, through normalized scaling exponents $\zeta(p)/\zeta(3)$ derived from structure functions up to order $p = 6$ under the ESS hypothesis. Our analysis yields two main results. First, the character of magnetic field fluctuations within the inertial range depends strongly on the spatial scale considered: scales near the transition region ($20$--$100\,d_i$, subrange R1) exhibit monofractal, super-Gaussian statistics, whereas scales deeper in the inertial range ($100$--$1000\,d_i$, subrange R2) display multifractal, intermittent statistics. This scale-dependent behavior is mutually consistent across both diagnostics. Second, no robust global trend is detected in the radial evolution of intermittency with either heliocentric distance $R$ or advection time $\tau_{\mathrm{adv}}$. However, the SDK analysis reveals a localized enhancement in non-Gaussianity at transition-region scales (R1) for intervals near aphelion relative to those near perihelion. This enhancement is not recovered when $\tau_{\mathrm{adv}}$ is used as the ordering parameter instead of $R$, and the normalized scaling exponents show only a weaker, more diffuse trend across both subranges.

These findings are broadly consistent with the wider landscape of solar wind turbulence observations across the heliosphere. Large-scale MHD turbulent systems generically display multifractal scaling in their higher-order statistics within the inertial range \citep{Politano1998, Wan2012}, and numerous studies confirm that magnetic field fluctuations at a wide range of heliocentric distances exhibit this multifractal inertial-range character \citep{Kiyani2013, Wawrzaszek2019, Alberti2020, Chhiber2021, S2022}, in agreement with our findings in the Martian upstream region. At scales smaller than $d_i$, entering the dispersive sub-ion range, observations near the Sun and at $1$~au reveal a transition toward monofractal, non-Gaussian statistics \citep{Kiyani2009, Kiyani2013, Chhiber2021}, corroborated by kinetic simulations in which ESS applied at sub-ion scales recovers a collapse toward linear, Kolmogorov-like scaling exponents while larger inertial-range scales retain multifractal deviations \citep{Wan2016}. Although this sub-ion transition occurs at scales smaller than those probed here, it reinforces the physical picture in which multifractality diminishes as the scale approaches the kinetic boundary. Most directly relevant to the present work, \citet{S2022} identified analogous scale-dependent behavior from the Alfvén region out to $1$~au: transition-region scales display weaker intermittency signatures consistent with super-Gaussian, monofractal statistics, whereas scales within the MHD inertial range develop full multifractal intermittency. Our results extend this picture to the Martian environment at $1.38$--$1.67$~au, where the same qualitative scale-dependent hierarchy is preserved.

A key result of our analysis is the direct correspondence between the rate of scale variation of the SDK and the degree of nonlinearity in the scaling exponents across R1 and R2. In R1, the SDK exhibits only a weak scale dependence, small negative slopes in $\kappa(\ell)$, and the normalized scaling exponents $\zeta(p)/\zeta(3)$ remain nearly linear, consistent with monofractal statistics. In R2, by contrast, $\kappa(\ell)$ increases steeply toward smaller scales, and the scaling exponents display a pronounced concave curvature deviating significantly from the K41 prediction. This correspondence demonstrates that it is the rate of scale variation of the kurtosis, rather than its local magnitude, that signals a multifractal, intermittent cascade. Indeed, higher absolute values of $\kappa$ at smaller lags are a well-known feature of plasma turbulence even in self-similar signals \citep{Marsch1994, SorrisoValvo1999}; what distinguishes intermittency is the growth of $\kappa$ with decreasing scale, not its instantaneous level.

The discrepancy between the radial signal detected by the SDK and the absence of a corresponding trend in the normalized scaling exponents $\zeta(p)/\zeta(3)$ can be understood in terms of the different sensitivities of the two diagnostics. The SDK is defined as the ratio $S_4(\ell)/[S_2(\ell)]^2$ and is therefore directly sensitive to the fourth-order moment, which lies at the boundary of statistical reliability for our dataset ($q_\mathrm{max} \approx 4$; \citealt{DudokdeWit2013}). Even a modest radial increase in the population of extreme-amplitude events, those responsible for the heavy tails of the increment PDF, will produce a detectable shift in $\kappa(\ell)$ without necessarily altering the lower-order moments that dominate the ESS regression. As demonstrated by \citet{S2022}, the normalized scaling exponents $\zeta(p)/\zeta(3)$ are primarily governed by moments of order $p \leq 3$, which remain nearly linear even when the SDK shows a clear radial trend. Consequently, a weak radial signal concentrated in the tails of the increment distribution, as suggested by the aphelion enhancement in $\kappa(\ell)$ at R1 scales, can be captured by the SDK while remaining below the detection threshold of the scaling exponent analysis at the available sample size. This interpretation is consistent with the findings of \citet{S2022}, who noted that methods relying on higher-order moments are primarily sensitive to extreme events constituting only $\sim 0.2\%$ of the fluctuations, and that a strengthening of intermittency can manifest in the SDK even when lower-order diagnostics remain unchanged. Resolving this discrepancy definitively would require either a larger dataset to improve the statistical reliability of higher-order moments, or the application of lower-order diagnostics such as the PVI method \citep[see,][]{Greco2008}, which is sensitive to the coherent structure population rather than the tails of the increment distribution. 

The absence of a robust global trend in the radial evolution of intermittency in our results is consistent with the transitional heliocentric range probed by MAVEN. Inside $1$~au, a general consensus has emerged from Helios, PSP, and Solar Orbiter observations reporting an increase in intermittency with heliocentric distance \citep{Marsch1994, Bruno2003, Yang2010, Alberti2020, S2022}, though the strength and character of this trend depend on the solar wind type considered, and a fully universal picture has not yet been established. Beyond $1$~au, observations by Ulysses and Voyager~1 from $1$ to $10$~au show a decrease in intermittency with radial distance across all magnetic field components \citep{Wawrzaszek2015, Wawrzaszek2019, Cuesta2022a}. Two competing physical interpretations have been proposed to explain this outer-heliosphere trend. \citet{Wawrzaszek2019} revisited the hypothesis that inertial-range intermittency is primarily of solar origin \citep{Veltri1999}, arguing that the weakening of solar drivers with distance reduces the level of intermittency. \citet{Greco2012}, by contrast, attributed intermittency to in-situ dynamical processes, arguing that advected coherent structures progressively break down with increasing radial distance. \citet{Cuesta2022a} offered a complementary perspective, suggesting that the contrasting inner and outer heliosphere trends reflect the degree of turbulence development: inside $1$~au, the solar wind turbulence has not yet reached a fully developed state, whereas beyond $1$~au the cascade matures and intermittency begins to weaken. Since the heliocentric distances examined here ($1.38$--$1.67$~au) lie directly between these two regimes, no straightforward monotonic trend is expected, and the absence of a clear global signal in our results is physically plausible. Nevertheless, a slight enhancement in non-Gaussianity is observed with increasing heliocentric distance in the SDK analysis, which disappears when advection time is used as the ordering parameter instead. In the inner heliosphere, \citet{S2022} reported a qualitatively similar behavior: an overall increase in kurtosis magnitude with $\tau_\mathrm{adv}$, concentrated at transition-region scales. Beyond $1$~au, \citet{Cuesta2022a} found the opposite trend, with kurtosis magnitude decreasing with distance. Taken together, these results suggest that the Martian environment at $1.38$--$1.67$~au occupies a transitional regime in which the competing processes driving the inner and outer heliosphere trends are approximately balanced, resulting in a weak net radial signal.

In contrast to most radial evolution studies, our dataset introduces an additional complexity: MAVEN's proximity to the Martian bow shock, where solar wind dynamics are locally modified. Although our dataset consists of pristine solar wind intervals identified upstream of Mars, potential influences from the Martian plasma environment cannot be entirely ruled out. In particular, upstream wave activity is known to affect scale-dependent kurtosis, since phase-randomizing structures impede kurtosis growth \citep{Wan2012, Cuesta2022a}. The occurrence rate of PCWs upstream of Mars is known to peak near perihelion \citep{Romanelli2016, Romeo2021}, and although we applied a spectral criterion to exclude PCW-contaminated intervals, residual wave activity below the detection threshold of the filter may still be present, particularly in near-perihelion intervals. If such residual activity systematically suppresses kurtosis magnitudes near perihelion, it would artificially enhance the apparent difference in non-Gaussianity between perihelion and aphelion groups and bias the ordering of events by heliocentric distance. This potential contamination therefore represents a systematic uncertainty in the observed aphelion enhancement in the SDK. Future analyses with more sensitive wave-detection criteria would be needed to fully disentangle this effect from a genuine radial trend.

Several limitations of the present analysis are worth noting. First, because MAVEN is in orbit around Mars, solar wind data are only available during the fraction of each orbit when the spacecraft is upstream of the bow shock, restricting the length and number of intervals available for study. This finite-size constraint limits the accessible range of spatial scales and reduces the statistical power of higher-order moment estimates, particularly at the largest scales within R2. Second, the low cadence of the SWIA instrument ($0.25$~Hz) compared to MAG ($32$~Hz) precluded the use of velocity field fluctuations, which would have allowed an independent characterization of intermittency in the velocity field and a direct assessment of the degree of Alfvénic alignment. Third, the analysis was performed on the total magnetic field increment $|\delta\mathbf{B}|$ without decomposing into components defined relative to the local mean field. An extension of this work to individual components in the mean-field-aligned (MFA) reference frame would allow the separation of parallel and perpendicular fluctuations and a more direct comparison with anisotropic turbulence theories \citep{Bruno2003, Wawrzaszek2019}. Fourth, the angle between the solar wind velocity and the background magnetic field $\theta_{VB}$  was not accounted for in the present analysis. As demonstrated by \citet{S2022}, quasi-perpendicular and quasi-parallel intervals exhibit substantially different intermittency levels, and the changing $\theta_{VB}$ distribution with heliocentric distance can mimic or mask genuine radial trends. Disentangling this geometric effect from a physical radial evolution represents an important direction for future work. Finally, while this study employed the SDK and normalized scaling exponents as intermittency diagnostics, complementary methods such as the Partial Variance of Increments \citep[PVI;][]{Greco2008} are sensitive to lower-order statistics and coherent structure populations that higher-order moment methods may miss \citep{S2022}. Applying the PVI method to the MAVEN dataset would provide an independent and complementary perspective on the radial evolution of coherent structures in the near-Mars solar wind. Addressing these limitations will be essential for building a more complete picture of intermittency in this transitional heliospheric regime. Future studies incorporating additional MAVEN observations could provide further insight into intermittency across a wider range of solar wind conditions and phases of the solar cycle. In addition, the multipoint measurements from the upcoming Escape and Plasma Acceleration and Dynamics Explorers (ESCAPADE) mission, complementary to those of MAVEN, offer a promising opportunity to advance our understanding of how turbulent structures evolve and interact with the Martian plasma environment.

\begin{acknowledgments}
I.L.~and N.A.~acknowledge financial support from the following grants: PIP Grant No.~11220200101752, UBACyT Grant No.~20020220300122BA and 20020250100107BA and Redes de Alto Impacto REMATE from Argentina. N.R.~is supported by NASA under award number 80GSFC24M0006.
\end{acknowledgments}


\end{document}